\documentclass[letterpaper]{article}
\usepackage[preprint]{aaai2027}
\usepackage[hyphens]{url}
\usepackage{graphicx}
\usepackage{caption}
\usepackage{natbib}
\usepackage{booktabs}
\usepackage{amsmath}
\newsavebox{\rqfindingcontent}
\newenvironment{rqfinding}[1]{%
    \par\smallskip
    \begingroup
    \begin{lrbox}{\rqfindingcontent}%
    \begin{minipage}{\dimexpr\columnwidth-2\fboxsep-2\fboxrule\relax}%
    \raggedright\textbf{Findings for #1.}\enspace
}{%
    \end{minipage}%
    \end{lrbox}%
    \noindent\fcolorbox{black}{black!8}{\usebox{\rqfindingcontent}}%
    \endgroup
    \par\smallskip
}

\title{SMARTool: Structured Memory-Augmented Retrieval for \\Realistic Multi-Turn Tool Selection}
\author{
    Guancen Li\textsuperscript{\rm 1},
    Kailong Wang\textsuperscript{\rm 2},
    Ling Shi\textsuperscript{\rm 3},
    Yongxin Zhao\textsuperscript{\rm 1}\thanks{Corresponding author.}
}
\affiliations{
    \textsuperscript{\rm 1}East China Normal University\\
    \textsuperscript{\rm 2}National University of Singapore\\
    \textsuperscript{\rm 3}Nanyang Technological University
}

\begin{document}
\maketitle

\begin{abstract}
Large tool libraries require information retrieval (IR) models to narrow tool candidates before LLM processing. In realistic multi-turn tool-use interactions, the current user request may omit evidence needed for the tool call, making accurate tool retrieval depend on whole context. Existing context-retrieval methods are not tailored to multi-turn tool use, while current benchmarks, featuring short histories and easily distinguishable gold tools, make this limitation difficult to detect. We present \textsc{SMARTool}, a context retrieval framework that organizes interaction history into typed, independently selectable records and ranks them by retrieval utility. To make this utility observable, we construct a stress setting that combines long histories with confusable, non-substitutable tools. Our Counterfactual Utility Learning (CUL) uses a frozen teacher to measure each record's effect on target-tool recall and distills this signal into a lightweight selector. \textsc{SMARTool} raises in-domain Recall@10 from 44.46 to 49.58 over query-only retrieval. More notably, under a one-record budget on T1, it achieves 40.74 Recall@10, outperforming the strongest evaluated relevance scorer by 20.56 points averaged across BGE and E5, while also improving two downstream pipelines without retraining.
\end{abstract}

\section{Introduction}

Tool-augmented large language models increasingly operate over tool libraries
too large to fit entirely within their context windows
\cite{shi2025toolsavvy}. Practical systems therefore employ information
retrieval (IR) models to narrow the library to a small candidate set
\cite{qin2024toolllm,qu2024completeness}. This retrieval stage becomes
especially critical in multi-turn conversations, where users often omit details
already established in earlier interactions
\cite{chakraborty2026t1,shen2026mem2actbench}, forcing the IR model to leverage
the dialogue history. Yet lightweight IR models struggle to process long,
heterogeneous interaction histories \cite{mo2024haconvdr}, motivating the
selective retrieval of useful context from that history.

\begin{figure}[!t]
    \centering
    \includegraphics[width=\columnwidth]{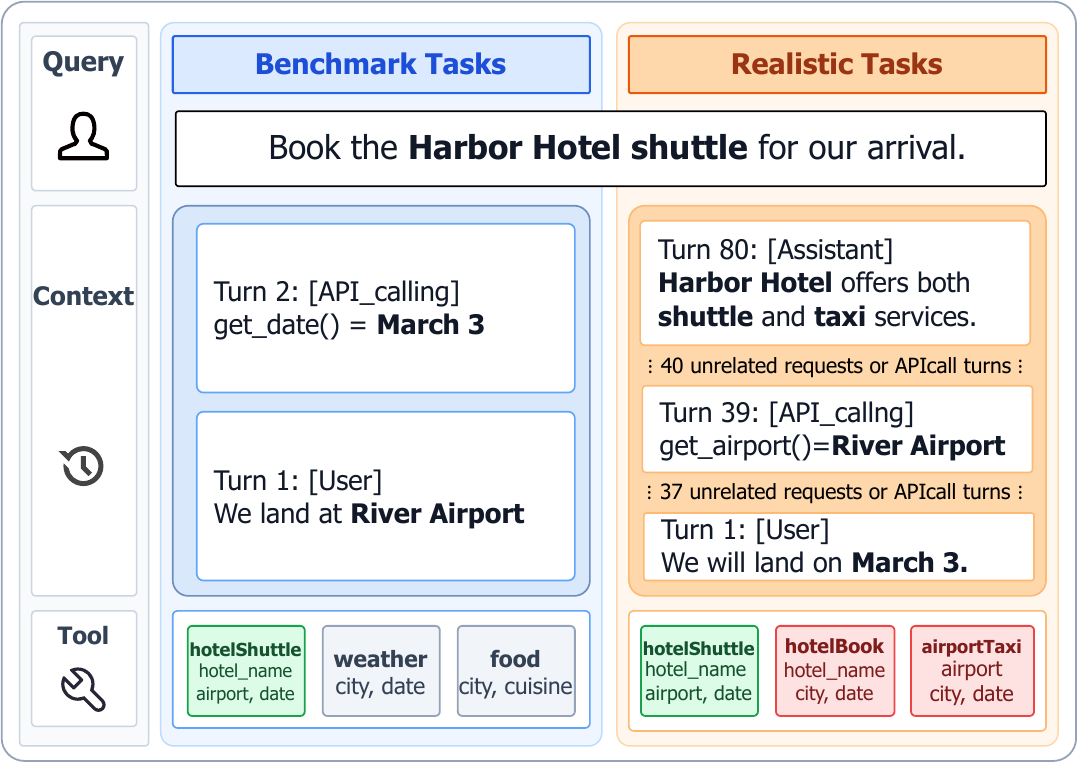}
    \caption{The same query under two retrieval conditions. A short,
        helpful history and unrelated alternatives (left) make the gold tool
        easy to identify, concealing which record matters. With a noisy history
        and highly similar candidate tools (right), airport and date constraints
        are dispersed, while a later hotel-shuttle record (turn 80) is more
        query-like but less useful, and can even pull retrieval toward
        another similar but incorrect tool (airportTaxi) .}
    \label{fig:reality-gap}
\end{figure}

Context retrieval for IR models spans three granularities. Dialogue-level query
rewriting compresses the full history but incurs online generation latency
\cite{ye2023informative,kachuee2024querygeneration}; turn-level encoding or
weighting avoids generation but exposes the IR model to coarse and redundant
context \cite{qu2019attentive,mo2024haconvdr}; sentence-level pruning better
fits localized tool evidence, but streaming truncation may break the structural
evidence of tool calls. It also typically selects context by semantic relevance
\cite{jiang2023longllmlingua,chirkova2025provence}. This assumption may appear
adequate when histories are short and candidate tools are easily distinguishable
(Figure~\ref{fig:reality-gap}, left): the most query-like records may also be
useful, and the gold tool may stand out. Under realistic conditions, however,
constraints are dispersed across a noisy history, and candidate tools share
highly similar schemas. Here, records that are semantically close to the query
may lack the sparse constraints needed to discriminate among similar tools, or
even pull retrieval toward a related but incorrect candidate. This gap is
difficult to observe in existing benchmarks: 43.5\% of multi-turn BFCL-v3
\cite{patil2025bfcl} and 29.2\% of WildToolBench \cite{yu2025wildtoolbench}
decisions contain at most three history records, while 69.2--96.3\% of gold
tools in isolated ToolRet subsets have at most three close neighbors. As a
result, the mismatch between semantic relevance and retrieval utility can remain
hidden.

To address these limitations, we present \textbf{S}tructured \textbf{M}emory-\textbf{A}ugmented \textbf{R}etrieval for realistic multi-turn \textbf{Tool} selection (\textsc{SMARTool}), a framework for retrieving dialogue context to augment IR models in multi-turn tool retrieval. \textsc{SMARTool} instead adopts typed, independently selectable interaction records as its context unit, avoiding online query rewriting and coarse turn-level context while preserving tool-use structure that sentence-level truncation may break. To expose retrieval utility obscured by existing benchmark tool pools, we construct a stress corpus that pairs these records with confusable, non-substitutable tools. Building on this foundation, Counterfactual Utility Learning (CUL) targets the gap between semantic relevance and retrieval utility: it uses a frozen IR model to estimate each record's counterfactual contribution to gold-tool recall and distills this signal into a lightweight selector, which requires only scoring and selecting each structured context record independently at inference.

\textsc{SMARTool} raises in-domain Recall@10 from the query-only baseline of 44.46 to 49.58; in contrast, Recent-3 and full-history retrieval fall to 42.22 and 36.56 despite retaining more records. Its advantage grows under tight memory budgets: on T1, a single \textsc{SMARTool}-selected record reaches an average Recall@10 of 40.74 across the BGE and E5 downstream retrievers, compared with 20.18 for the strongest evaluated relevance scorer. As a plug-and-play front-end, \textsc{SMARTool} also improves two fixed downstream pipelines without retraining. Our contributions are:
\begin{itemize}
    \item \textbf{A record-level context retrieval framework} that organizes 8,313 multi-turn tool decisions into 95,434 typed, independently selectable interaction records, preserving tool-use structure at a retrieval-compatible granularity.
    \item \textbf{A clean-preserving stress corpus} that expands the tool pool to 23,356 tools with 6,929 audited, confusable, non-substitutable siblings while preserving every original tool and gold assignment.
    \item \textbf{Counterfactual Utility Learning (CUL)}, which supervises context selection with each record's counterfactual contribution to gold-tool recall rather than its semantic relevance.
\end{itemize}

\section{Related Work}

\paragraph{Tool use and multi-turn benchmarks.}
Toolformer and ReAct learn API use or interleave reasoning with action
\cite{schick2023toolformer,yao2023react}, while API-Bank, APIGen, ToolACE, and
BFCL support function-calling training and evaluation
\cite{li2023apibank,liu2024apigen,liu2024toolace,patil2025bfcl}.
MTU-Bench, T1, and Mem2ActBench extend evaluation to multi-turn planning,
memory-dependent actions, and noisy histories
\cite{wang2025mtubench,chakraborty2026t1,shen2026mem2actbench}; other benchmarks
broaden the behavioral settings \cite{wang2025hammerbench,yao2024taubench,
yu2025wildtoolbench}. They motivate persistent context but do not isolate the
retrieval effect of an individual history record. Their end-task or aggregate
scores also leave memory-selection failures entangled with subsequent tool
selection and call generation.

\paragraph{Tool retrieval before invocation.}
At library scale, ToolLLM retrieves from more than 16{,}000 APIs, and ToolRet
formalizes the preceding retrieval stage as a standalone IR task
\cite{qin2024toolllm,shi2025toolsavvy}. Later methods target multi-tool
completeness, field-aware matching, description expansion or rewriting, and
retriever alignment \cite{qu2024completeness,tang2026multifield,
lu2025underdocumented,guo2026rewritedesc,xu2024enhancing,
zhang2024dataefficient}. ToolGen unifies retrieval and calling through
generation, while SkillRouter uses a retrieve-and-rerank pipeline
\cite{wang2025toolgen,zheng2026skillrouter}. ToolDreamer generates hypothetical
tool descriptions to bridge query--tool mismatch, and ToolScope merges and
filters overlapping inventories
\cite{sengupta2026tooldreamer,liu2026toolscope}. AutoTool instead exploits
tool-transition statistics to reduce LLM calls \cite{jia2026autotool}. These
methods modify the query, tool representation, or selection architecture;
\textsc{SMARTool} selects the interaction records that condition an otherwise
unchanged retriever. Whereas ToolScope reduces inventory overlap through
merging and filtering, our complementary stress construction retains the fixed
source inventories and injects controlled, non-substitutable schema siblings.

\paragraph{Query and context management.}
Query-side methods rewrite dialogue into a retrieval query or generate a
tool-oriented query
\cite{ye2023informative,mao2023search,kachuee2024querygeneration}, and CONQRR
trains the rewriter with a retrieval reward instead of a reference rewrite
\cite{wu2022conqrr}. Conversational retrievers encode the query together with
its history: ConvDR distills few-shot conversational representations, attentive
history selection weights earlier turns, and HAConvDR mines supervision from the
measured impact of individual historical turns
\cite{yu2021convdr,qu2019attentive,mo2024haconvdr}. Context-side methods
compress or prune downstream context: LongLLMLingua performs question-aware
compression, Provence combines relevance reranking with learned pruning, and
MemoRAG uses global memory to guide retrieval
\cite{jiang2023longllmlingua,chirkova2025provence,qian2025memorag}.
Structural-memory studies further examine how memory organization affects
agent behavior \cite{zeng2024structuralmemory}. Closest to our setting,
MemGuide selects multi-session memories by task intent and missing-slot
coverage for downstream completion \cite{du2026memguide}. \textsc{SMARTool}
instead types heterogeneous records and supervises each query--record pair by
its signed effect on a fixed retriever's gold-tool recall. HAConvDR provides the
closest supervision signal, but it scores whole turns for passage retrieval and
trains the retriever itself, whereas our target is the signed marginal effect of
one typed record on tool ranking under a frozen retriever and a pool of
near-identical schemas.

\paragraph{Outcome-aligned selection.}
RICo measures the contribution of instruction-tuning samples to downstream
model performance and distills these scores into a lightweight selector
\cite{yang2026rico}. LTRGR similarly aligns an intermediate generation
objective with final passage ranking through an additional learning-to-rank
stage \cite{li2024ltrgr}. They establish the value of outcome-aligned
supervision, but operate on training-data selection or a trainable generative
retriever. Unlike RICo's query-independent training-set score, CUL is
conditioned on the current query and can assign different utilities to the
same record across decisions.

\begin{figure*}[t]
    \centering
    \includegraphics[width=.96\textwidth]{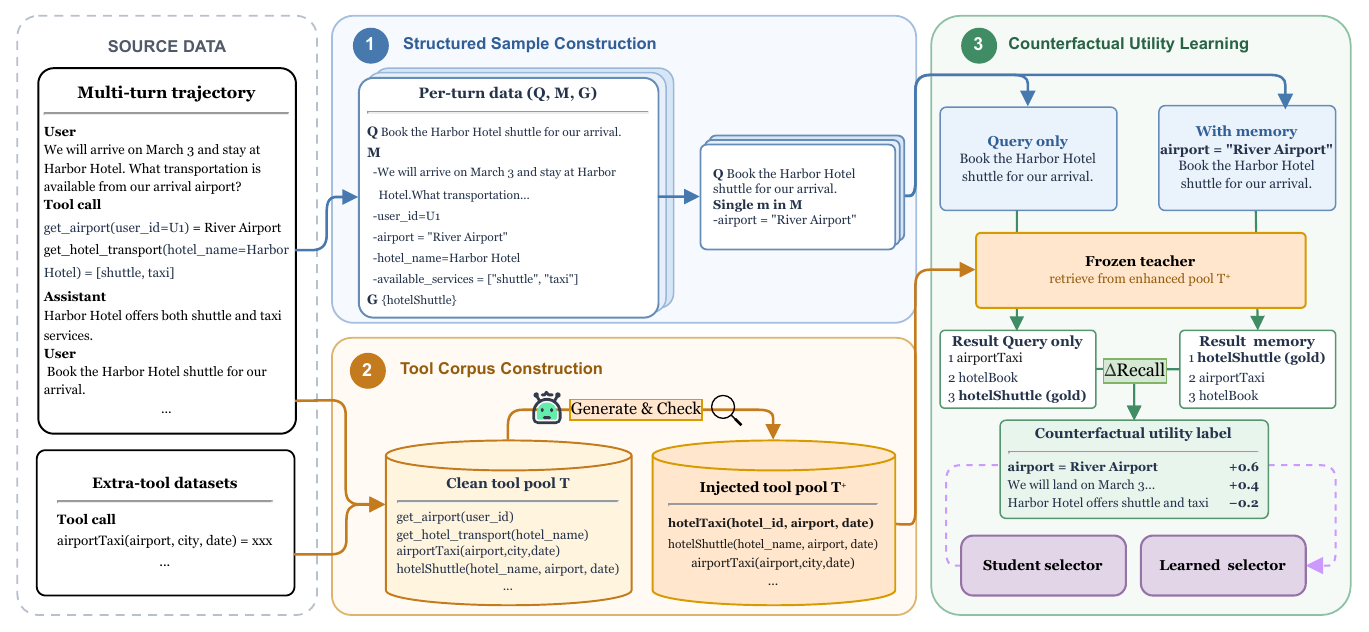}
    \caption{Overview of \textsc{SMARTool}. Each tool-decision turn in a
        multi-turn trajectory is converted into \textbf{$(q,M,G)$}: the current request
        becomes $q$, prior user utterances, API calls, and API returns form
        $M$, and the required tools form $G$. The memory bank is then unfolded
        into individual \textbf{query--memory pairs} $(q,m_i)$. In parallel,
        tool schemas from the trajectories and additional tool datasets are
        aligned into the clean pool $T$. LLMs generate and audit
        \textbf{confusable but non-substitutable} sibling tools, which are
        injected into $T$ to form the \textbf{stress corpus} $T^+$. For each
        $(q,m_i)$ pair, teacher retrieves from the same $T^+$ using
        $q$ and $[m_i;q]$. The resulting two rankings are compared by
        $\Delta$Recall to assign a \textbf{signed utility label} to $m_i$.}
    \label{fig:smartool-pipeline}
\end{figure*}

\section{Methodology}

\textsc{SMARTool} formulates history selection as outcome-aligned retrieval
rather than relevance filtering. Its core mechanism, Counterfactual Utility
Learning (CUL), assigns each history record a signed target according to how it
changes gold-tool recall under a fixed retriever. Estimating this target
requires two conditions: individual records whose effects can be isolated, and
a candidate pool in which local ranking changes are observable. Structured
Sample Construction provides the former by decomposing interaction trajectories
into typed, independently selectable records, while Tool Corpus Construction
provides the latter by retaining the original tools and gold assignments while
introducing confusable but non-substitutable siblings.

\subsection{Structured Sample Construction}

The goal of Structured Sample Construction is to transform multi-turn
interaction histories into record-level evidence suitable for
tool-oriented context pruning. For each tool-decision turn $t$, we construct
a sample $(q_t,M_t,G_t)$, where $q_t$ denotes the current user request,
$G_t$ is the set of tools required at that turn, and $M_t$ contains the
interaction evidence available before the decision. Rather than treating
the preceding history as a single context block, $M_t$ exposes its evidence
as independently selectable records, allowing the utility and inclusion of
each record to be evaluated separately for the current tool-retrieval
decision.

To construct $M_t$, we convert each trajectory into an ordered interaction
sequence and retain three types of evidence. Prior user utterances preserve
earlier goals and constraints; API calls capture invoked tools and their
arguments; and API returns record the external states or evidence produced
by those actions. Each record $m_i \in M_t$ retains its evidence type together
with its temporal and session provenance. This typed, provenance-preserving
representation keeps complementary evidence channels distinct and supplies
CUL with consistent, attributable units from which retrieval contexts can
be selectively composed.

We instantiate this construction using trajectories from Mem2ActBench
\cite{shen2026mem2actbench} and BFCL \cite{patil2025bfcl}, covering both
long-horizon memory-intensive sessions and shorter agentic or multi-turn
tool-use trajectories. After turn-level alignment and deduplication, the
resulting corpus contains 8{,}313 tool-decision samples: 5{,}115 from
Mem2ActBench, 2{,}920 from BFCL-v4 agentic tasks, and 278 from BFCL-v3
multi-turn tasks. Among them, 7{,}064 samples contain nonempty memory banks.
These banks comprise 95{,}434 records---34{,}945 user utterances, 33{,}991
API calls, and 26{,}498 API returns---with an average, median, and maximum
bank size of 11.48, 7, and 88 records, respectively.

\subsection{Tool Corpus Construction}

Tool Corpus Construction addresses a limitation of existing tool-retrieval
benchmarks: gold tools are often semantically isolated, suppressing the ranking
changes needed to observe history utility. We introduce confusable but
non-substitutable alternatives around the original tools. The resulting local
competition amplifies the utility signal measured by CUL, yields a more
realistic tool corpus with locally confusable candidates, and supports
controlled evaluation of history selection without changing the retrieval
targets.

We begin by collecting tools from Mem2ActBench
\cite{shen2026mem2actbench}, APIGen \cite{liu2024apigen}, HammerBench
\cite{wang2025hammerbench}, WildToolBench \cite{yu2025wildtoolbench}, and BFCL
\cite{patil2025bfcl}, and normalize their names, descriptions, and parameter
requirements into a shared retrieval representation. Cross-source duplicates
are merged based on normalized tool identity and parameter structure, while
source-specific aliases are preserved. The required tools extracted from each
interaction trajectory are then resolved to clean-pool tool IDs, ensuring
consistency with their original gold assignments. We further encode all clean
tools using their names, descriptions, and interface specifications and
partition them into BGE-based semantic neighborhoods
\cite{xiao2024cpack}. Within this space, tools associated with observed gold
calls are preferentially selected as anchors.

Inside each neighborhood, we allocate more sibling candidates to sparse
neighborhoods while limiting additions to already dense ones. Conditioned on
an anchor, its semantic neighbors, and the corresponding query--history
context, a generator LLM produces candidates under five controlled roles:
\emph{function shift} preserves the broad domain but changes the operation or
output contract; \emph{extra required parameter} introduces a required input
unavailable in the current context; \emph{renamed required key} replaces an
anchor's required key with an incompatible, non-synonymous key;
\emph{required--optional flip} makes an optional or previously absent input
required; and \emph{parameter-type shift} changes the type, format, or
structure of an input so that the original value is incompatible. We first
apply deterministic filters to enforce schema validity, role consistency, and
uniqueness. A separate reviewer LLM then evaluates each candidate against the
original query and visible history, independently assessing semantic
confusability and functional substitutability. Only candidates that are
confusable but non-substitutable are retained; others are discarded or
regenerated. The full quota allocation, generation, filtering, and
regeneration procedure is detailed in the appendix.

Let $S$ denote the accepted sibling set. We inject these tools without
modifying the clean pool, yielding the stress corpus $T^+=T\cup S$. The
resulting corpus serves as a fixed candidate pool for counterfactual utility
labeling and enables paired clean-versus-stress evaluation under unchanged
retrieval targets. In total, the clean pool $T$ contains 16{,}427 tools
distributed across 496 semantic neighborhoods. The construction accepts
6{,}929 siblings covering all 496 neighborhoods, producing a 23{,}356-tool
stress corpus while retaining every clean tool and its resolved gold
assignments.

\subsection{Counterfactual Utility Learning}

Semantic relevance alone cannot determine whether a history record improves
or interferes with gold-tool retrieval. Building on the structured history
records and the augmented tool corpus, Counterfactual Utility Learning (CUL)
turns this distinction into outcome-aligned supervision. CUL evaluates each
independently selectable record in the same stress corpus, where locally
confusable tools expose its effect on gold-tool ranking. With the candidate
corpus and retrieval targets fixed, a frozen teacher assigns signed utility
according to the retrieval change caused by augmenting the current query with
that record. The resulting utility supervises both record inclusion and
within-history ordering.

\subsubsection{Counterfactual Utility Labels}

Given a tool-decision sample $(q,M,G)$ and the stress corpus $T^+$, a frozen
teacher \cite{lee2024nvembed} produces a baseline ranking $r(q,T^+)$ and, for
each $m_i\in M$, an augmented ranking $r([m_i;q],T^+)$. Gold-tool coverage at
cutoff $k$ is defined as
\begin{equation}
R_k(x;G)=
\frac{\left|G\cap\operatorname{Top}_k(r(x,T^+))\right|}{|G|},
\label{eq:teacher-recall}
\end{equation}
where $r(x,T^+)$ is the teacher ranking over $T^+$. Because both rankings use
the same query intent, gold set, teacher, and candidate corpus, their difference
isolates the retrieval effect of the added history record:
\begin{equation}
\Delta R_k(q,m_i;G)
=
R_k([m_i;q];G)-R_k(q;G).
\label{eq:recall-delta}
\end{equation}

CUL aggregates these changes across a set of retrieval cutoffs $\mathcal K$:
\begin{equation}
u_i=
\sum_{k\in\mathcal K}\alpha_k\Delta R_k(q,m_i;G),
\qquad
\alpha_k\geq0,\quad \sum_{k\in\mathcal K}\alpha_k=1.
\label{eq:counterfactual-utility}
\end{equation}
A positive $u_i$ indicates that $m_i$ improves gold-tool coverage, whereas a
negative value indicates retrieval interference. Aggregating across cutoffs
reduces dependence on a single handoff boundary while preserving the direction
of the record's effect.

A zero utility label is informative only when the teacher has an opportunity
to expose a retrieval change. We therefore retain all nonzero-utility pairs and
retain zero-utility pairs only when a gold tool is reachable in at least one of
the paired rankings. This removes cases in which the absence of an observed
change results from an uninformative retrieval region rather than neutral
historical evidence. The cutoff set, aggregation weights, and opportunity
criterion are specified in the appendix.

\subsubsection{Utility-Guided Selector Training}

CUL distills the counterfactual labels into a lightweight selector
$s_i=f_\theta(q,m_i)$. The selector must support two related decisions: the
sign and magnitude of $s_i$ determine whether a record should be included,
while its relative value determines which records should be preferred under a
fixed memory budget. We therefore separate utility learning into pointwise
estimation followed by within-bank ordering refinement.

The pointwise objective regresses the signed teacher utility:
\begin{equation}
\mathcal L_{\mathrm{pt}}
=
\frac{\sum_i w(u_i)(s_i-u_i)^2}
     {\sum_i w(u_i)},
\label{eq:pointwise-loss}
\end{equation}
where $w(u_i)$ increases with $|u_i|$. This gives greater influence to records
with clear positive or negative retrieval effects while preserving the
continuous utility scale.

Pointwise estimation alone does not directly enforce the relative ordering
required by budgeted selection. For two sufficiently separated records $m^+$
and $m^-$ from the same memory bank, with $u^+>u^-$, we match the predicted
score difference to their teacher-utility difference:
\begin{equation}
\mathcal L_{\mathrm{pair}}
=
\big[(s^+-s^-)-(u^+-u^-)\big]^2.
\label{eq:pairwise-loss}
\end{equation}
The refinement phase combines the pointwise and pairwise objectives:
\begin{equation}
\mathcal L_{\mathrm{mix}}=(1-\lambda)\mathcal L_{\mathrm{pt}}
    +\lambda\mathcal L_{\mathrm{pair}},
\label{eq:mixed-loss}
\end{equation}
Maintaining the pointwise objective preserves the signed inclusion boundary,
while pairwise refinement sharpens the within-bank ordering used for
fixed-budget selection. The learned scores can consequently be used either to
retain records with positive predicted utility or to select the highest
scoring records under a specified budget. Model architecture, pair
construction, loss weighting, and training configuration are provided in the
appendix.

\section{Experiments}

We evaluate \textsc{SMARTool} through three research questions:
\begin{itemize}
    \item \textbf{RQ1:} Is context selection necessary for tool retrieval in
          realistic tool environments?
    \item \textbf{RQ2:} Under the same memory budget, does measured
          retrieval utility outperform semantic relevance?
    \item \textbf{RQ3:} Does the learned utility ordering transfer without
          retraining across conversation datasets, tool retrievers, and
          downstream retrieval pipelines?
\end{itemize}

\subsection{Experimental Setup}

\paragraph{Datasets and protocol.}
We construct all splits at the session level to prevent interaction history
from crossing partitions. The 7{,}064 instances with nonempty history are
divided into 5{,}612/708/744 training, development, and test instances from
disjoint sessions. The in-domain test set combines Mem2ActBench and BFCL
agentic and multi-turn interactions, while MTU-Bench
\cite{wang2025mtubench} and T1 \cite{chakraborty2026t1} evaluate transfer to
new conversation distributions and extended tool indices. All collections
are evaluated in the locally competitive tool environment constructed above.
The selector is trained only on the in-domain split and reused without
retraining for all transfer and downstream experiments. Our evaluation
focuses on retrieving the target tool identities; argument generation is
outside its scope.

\paragraph{Retrievers and metrics.}
To determine whether counterfactual utility transfers beyond a particular
retrieval function, we evaluate two frozen tool retrievers:
BGE-large-en-v1.5 \cite{xiao2024cpack} and multilingual-E5-base
\cite{wang2024multilinguale5}. Recall@10 measures gold-tool coverage, while
binary-relevance NDCG@10 \cite{jarvelin2002cumulated} measures their positions
in the retrieved list. Both metrics are macro-averaged within each
collection.

\paragraph{Baselines and controls.}
The comparisons separate context volume from the signal used to select
history. Query only and full history provide lower- and upper-context
controls. Recent selects records by turn distance, BM25
\cite{robertson2009probabilistic} uses lexical overlap, and
mxbai-rerank-large-v1 \cite{shakir2024mxbairerank} and Provence
\cite{chirkova2025provence} represent learned semantic relevance. The latter
methods are the closest matched alternatives to \textsc{SMARTool}: they rank
the same records under the same budget but do not observe their measured
effect on target-tool retrieval.

For fixed-budget comparisons, every method selects $\min(K,|M|)$ records at
$K\in\{1,2,3\}$. We separately evaluate the thresholded policy $s_i>0$,
allowing the learned utility scores to determine how many records are
retained. The 744-instance in-domain test uses the 23{,}356-tool stress
corpus; MTU-Bench and T1 contribute 353 and 19{,}900 transfer instances,
respectively. Full collection compositions, implementation settings, and
per-pipeline configurations are provided in the technical appendix.

\subsection{Necessity of Selective Memory}
\label{sec:necessity-results}

Structured records make individual interactions selectable, but do not
determine which records should enter tool retrieval. We therefore test whether
retrieval benefits from a selected subset of history or simply from providing
more or more recent context. Table~\ref{tab:context-controls} holds the
retriever and tool index fixed while varying only the retrieval input: the
current query, three recent records, the complete history, or records retained
by the thresholded \textsc{SMARTool} policy.

\begin{table}[!ht]
    \centering
    \small
    \setlength{\tabcolsep}{11pt}
    \begin{tabular}{@{}lrrr@{}}
        \toprule
        Policy & R@10 & N@10 & Mem. \\
        \midrule
        Query only & 44.46 & 34.05 & 0.00 \\
        Recent-3 & 42.22 & 30.48 & 2.83 \\
        Full history & 36.56 & 25.90 & 14.38 \\
        \midrule
        \textbf{\textsc{SMARTool}} & \textbf{49.58} & \textbf{37.26} & \textbf{2.55} \\
        \bottomrule
    \end{tabular}
    \caption{History controls under a fixed retriever and tool index.
        R and N denote Recall@10 and NDCG@10; Mem. is the mean number of
        retained records.}
    \label{tab:context-controls}
\end{table}

Providing additional history without utility selection does not improve tool
retrieval. Recent-3 and full history both fall below the query-only Recall@10
of 44.46, while full history drops to 36.56 despite retaining 14.38 records.
In contrast, \textsc{SMARTool} reaches 49.58 with only 2.55 records. Recent-3
retains a comparable number of records but remains 7.36 points lower, showing
that the benefit comes from which evidence is retained rather than how much
history is provided. NDCG@10 follows the same pattern: indiscriminate and
recency-based history also lowers the position of gold tools, whereas
utility-selected history improves it.

\begin{rqfinding}{RQ1}
In a realistic tool environment, more or more recent history does not improve
retrieval by itself. Selecting a small utility-positive subset improves both
gold-tool coverage and ranking.
\end{rqfinding}

RQ1 establishes that structured history must still be selectively admitted
into retrieval. We next compare counterfactual utility with recency and
semantic relevance under matched memory budgets.

\FloatBarrier

\subsection{Fixed-Budget Utility Selection}
\label{sec:fixed-budget-results}

\begin{table*}[t]
    \centering
    \small
    \setlength{\tabcolsep}{0pt}
    \begin{tabular*}{\textwidth}{@{}l@{\hspace{7pt}}c@{\extracolsep{\fill}}*{17}{c}@{}}
        \toprule
        & \multicolumn{6}{c}{In-domain} & \multicolumn{6}{c}{MTU} & \multicolumn{6}{c}{T1} \\
        \cmidrule(lr){2-7}\cmidrule(lr){8-13}\cmidrule(l){14-19}
        & \multicolumn{2}{c}{$K{=}1$} & \multicolumn{2}{c}{$K{=}2$} & \multicolumn{2}{c}{$K{=}3$}
        & \multicolumn{2}{c}{$K{=}1$} & \multicolumn{2}{c}{$K{=}2$} & \multicolumn{2}{c}{$K{=}3$}
        & \multicolumn{2}{c}{$K{=}1$} & \multicolumn{2}{c}{$K{=}2$} & \multicolumn{2}{c}{$K{=}3$} \\
        \cmidrule(lr){2-3}\cmidrule(lr){4-5}\cmidrule(lr){6-7}
        \cmidrule(lr){8-9}\cmidrule(lr){10-11}\cmidrule(lr){12-13}
        \cmidrule(lr){14-15}\cmidrule(lr){16-17}\cmidrule(l){18-19}
        Method & R & N & R & N & R & N & R & N & R & N & R & N & R & N & R & N & R & N \\
        \midrule
        \multicolumn{19}{@{}c@{}}{\textbf{BGE-large}} \\
        \midrule
        Recent & 46.95 & 35.24 & 45.86 & 33.36 & 43.22 & 31.05 & 36.87 & 24.70 & 45.00 & 31.14 & 52.88 & 36.11 & 6.39 & 2.58 & 26.88 & 14.59 & 19.50 & 10.08 \\
        BM25 & 44.24 & 32.47 & 42.24 & 30.22 & 38.88 & 27.57 & 42.40 & 27.95 & 47.97 & 31.04 & 50.61 & 34.28 & 6.30 & 2.62 & 4.97 & 2.32 & 4.67 & 2.40 \\
        Prov.-rerank. & 48.26 & 36.32 & 48.80 & 36.37 & 46.53 & 34.72 & 41.08 & 28.17 & 46.08 & 30.99 & 50.33 & 33.96 & 10.46 & 4.93 & 14.89 & 7.14 & 13.84 & 6.83 \\
        mxbai-rerank & 47.85 & 36.24 & 48.10 & 35.06 & 46.50 & 33.67 & 42.97 & 29.96 & 50.42 & 34.40 & \textbf{55.57} & 38.28 & 14.31 & 6.39 & 17.32 & 8.09 & 16.60 & 7.72 \\
        \textsc{SMARTool} & \textbf{49.47} & \textbf{37.25} & \textbf{50.39} & \textbf{36.79} & \textbf{48.20} & \textbf{34.79} & \textbf{47.21} & \textbf{33.11} & \textbf{52.88} & \textbf{37.58} & \textbf{55.57} & \textbf{39.25} & \textbf{36.52} & \textbf{18.83} & \textbf{36.33} & \textbf{19.47} & \textbf{27.70} & \textbf{13.78} \\
        \midrule
        \multicolumn{19}{@{}c@{}}{\textbf{multilingual-E5}} \\
        \midrule
        Recent & 43.60 & 33.32 & 42.17 & 31.54 & 41.23 & 29.90 & 36.02 & 23.35 & 44.66 & 28.75 & 48.16 & 31.78 & 14.30 & 6.25 & \textbf{49.73} & \textbf{32.22} & \textbf{45.12} & \textbf{24.79} \\
        BM25 & 41.63 & 31.34 & 40.47 & 29.30 & 39.05 & 27.79 & 36.31 & 24.12 & 41.27 & 27.89 & 44.24 & 28.40 & 15.20 & 6.34 & 14.92 & 6.17 & 16.64 & 6.74 \\
        Prov.-rerank. & 43.74 & 32.30 & 43.20 & 32.08 & 41.94 & 31.23 & 36.73 & 25.32 & 42.21 & 27.30 & 45.14 & 30.22 & 18.72 & 8.46 & 25.78 & 12.07 & 31.17 & 14.85 \\
        mxbai-rerank & 44.36 & 32.80 & 43.94 & 32.44 & 43.15 & \textbf{31.96} & 39.71 & 26.70 & 45.42 & 29.27 & 49.06 & 32.63 & 26.05 & 11.31 & 30.68 & 14.24 & 34.96 & 16.63 \\
        \textsc{SMARTool} & \textbf{45.33} & \textbf{33.53} & \textbf{44.10} & \textbf{32.64} & \textbf{43.58} & 31.75 & \textbf{44.10} & \textbf{28.24} & \textbf{47.21} & \textbf{30.43} & \textbf{50.38} & \textbf{33.38} & \textbf{44.95} & \textbf{24.40} & 48.04 & 26.83 & \textbf{45.12} & 23.56 \\
        \bottomrule
    \end{tabular*}
    \caption{Fixed-budget history selection across collections and frozen
        retrievers. Every method selects the same number $K$ of records.
        R and N denote Recall@10 and NDCG@10. Bold marks the best displayed
        method in each retriever--collection--budget cell; tied maxima are
        both bold.}
    \label{tab:main-retrieval}
\end{table*}

RQ2 first asks whether counterfactual retrieval utility provides a more
effective selection signal than recency and semantic relevance. Every method
receives the same query and memory bank, selects the same number of records,
and uses the same frozen tool retriever. Each comparison therefore isolates
the quality of the record ordering rather than differences in context budget
or retrieval capacity.

At matched budgets, \textsc{SMARTool} attains the highest or tied-highest
Recall@10 in 17 of the 18 retriever--collection--budget comparisons.
After averaging BGE and E5, it leads all nine collection--budget comparisons.
NDCG@10 follows the same overall pattern, showing that utility-selected
history improves both whether a gold tool is retrieved and where it appears
in the returned list.

The advantage is most visible when the history budget is smallest. In-domain,
semantic relevance remains a workable proxy and \textsc{SMARTool} improves
over the strongest semantic reranker by about one Recall@10 point. On T1,
however, one utility-selected record reaches 40.74 Recall@10, compared with
20.18 for the strongest relevance-based selector. Increasing the relevance
selector to three records does not close the gap, indicating that its
limitation is not insufficient context but failure to rank the useful record
first.

The counterfactual labels explain this difference. Among 407 held-out banks
that permit within-bank comparison, the BM25-top record has non-positive
utility in 78.1\% of cases. Recency is also an incomplete proxy: among the
194 banks containing positive-utility evidence, the three most recent records
miss every positive record in 25.8\% of cases. Lexical overlap and temporal
proximity can therefore identify plausible context without identifying the
record that actually improves target-tool retrieval.

Across budgets, \textsc{SMARTool} consistently prioritizes the most useful
record while retaining complementary evidence when more context is allowed.
These results establish counterfactual utility as a stronger history-selection
signal than recency or semantic relevance. The next experiment isolates how
pointwise and pairwise supervision contribute to learning this ordering.

\subsection{Utility-Learning Ablations}
\label{sec:utility-ablations}

\begin{figure}[t]
    \centering
    \includegraphics[width=\columnwidth]{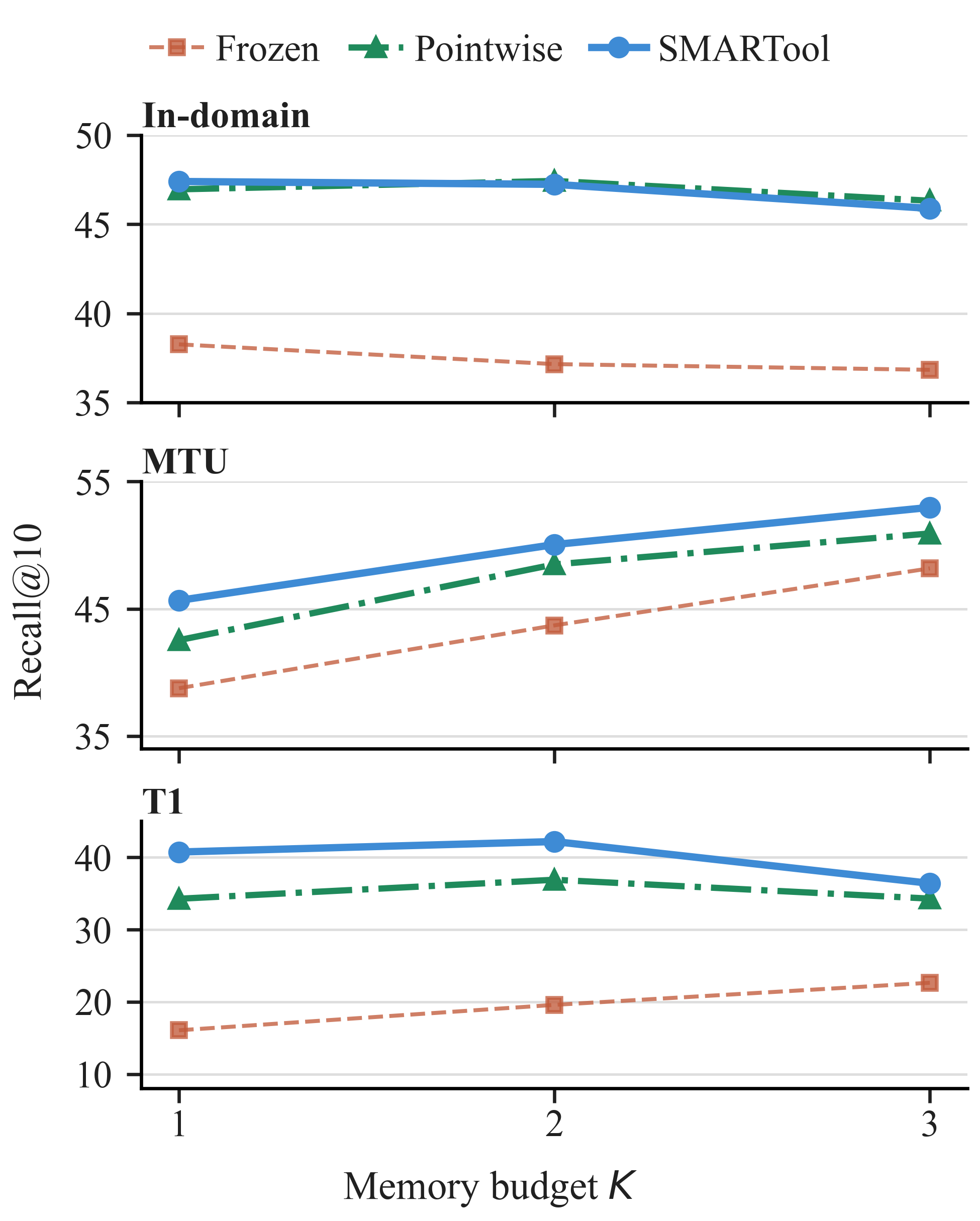}
    \caption{Ablation configurations across collections. Frozen uses the
        original representation, Pointwise uses utility-only training, and
        \textsc{SMARTool} uses final two-phase training. Each point averages
        Recall@10 over BGE and E5 at memory budget $K$; panel-specific vertical
        ranges improve legibility while ticks retain absolute values.}
    \label{fig:utility-ablation}
\end{figure}

To identify where RQ2's gain originates, Figure~\ref{fig:utility-ablation}
holds the memory banks, budgets, and frozen BGE/E5 retrievers fixed. The three
configurations isolate distinct capabilities: Frozen tests the pretrained
semantic ordering, Pointwise learns signed counterfactual utility, and the
final two-phase run adds within-bank margin supervision.

Pointwise supervision supplies the main shift beyond semantic representation.
In-domain, it raises Recall@10 from 38.26/37.15/36.83 for Frozen to
46.96/47.43/46.32 at $K=1/2/3$, showing that signed targets provide selection
information absent from the pretrained semantic space. Across collections,
Pointwise improves over Frozen by 10.23/10.79/7.96 points at $K=1/2/3$, and
the final two-phase configuration adds another 3.34/2.22/1.25 points. The two
objectives therefore contribute complementary gains.

Pairwise refinement plays a different role. The learned models remain within
0.44 points in-domain, but the final configuration improves all six MTU/T1
budget cells by 1.56--6.47 points over Pointwise. The largest margin occurs at
$K=1$, where a wider window cannot compensate for ranking the wrong record
first. Pairwise supervision therefore primarily sharpens transferable
ordering rather than raising its in-domain scale.

\begin{rqfinding}{RQ2}
At matched budgets, utility separates most clearly from relevance at $K=1$ and
under transfer. Pointwise supervision establishes the signed utility scale, and
pairwise refinement converts it into the ordering that transfers, improving
every tested OOD cell.
\end{rqfinding}

\FloatBarrier

\subsection{Plug-and-Play Downstream Integration}
\label{sec:downstream-results}

Table~\ref{tab:main-retrieval} and Figure~\ref{fig:utility-ablation} establish
the first two levels of RQ3. Without retraining, the selector remains effective
when moved from the in-domain collection to MTU and T1, and when utility labels
produced by the NV-Embed-v2 teacher are consumed through the frozen BGE and E5
tool retrievers. The final test asks whether the same ordering remains useful
after it is inserted into downstream retrieval pipelines with their own query
processing and ranking functions.

We compare query only, Recent, Provence, and \textsc{SMARTool} over
$K\in\{1,2,3\}$ on 497 held-out Mem2ActBench instances, 352 evaluable MTU
instances, and a fixed 500-instance T1 subset. SkillRouter
\cite{zheng2026skillrouter} represents learned embedding retrieval followed
by neural reranking, whereas the MFTR-style pipeline
\cite{tang2026multifield} combines LLM query fusion with structured
description and parameter-field matching. Both pipelines remain fixed across
conditions; only the history admitted into their retrieval input changes.
Full pipeline configurations are provided in the technical appendix.

\begin{figure}[!t]
    \centering
    \includegraphics[width=\columnwidth]{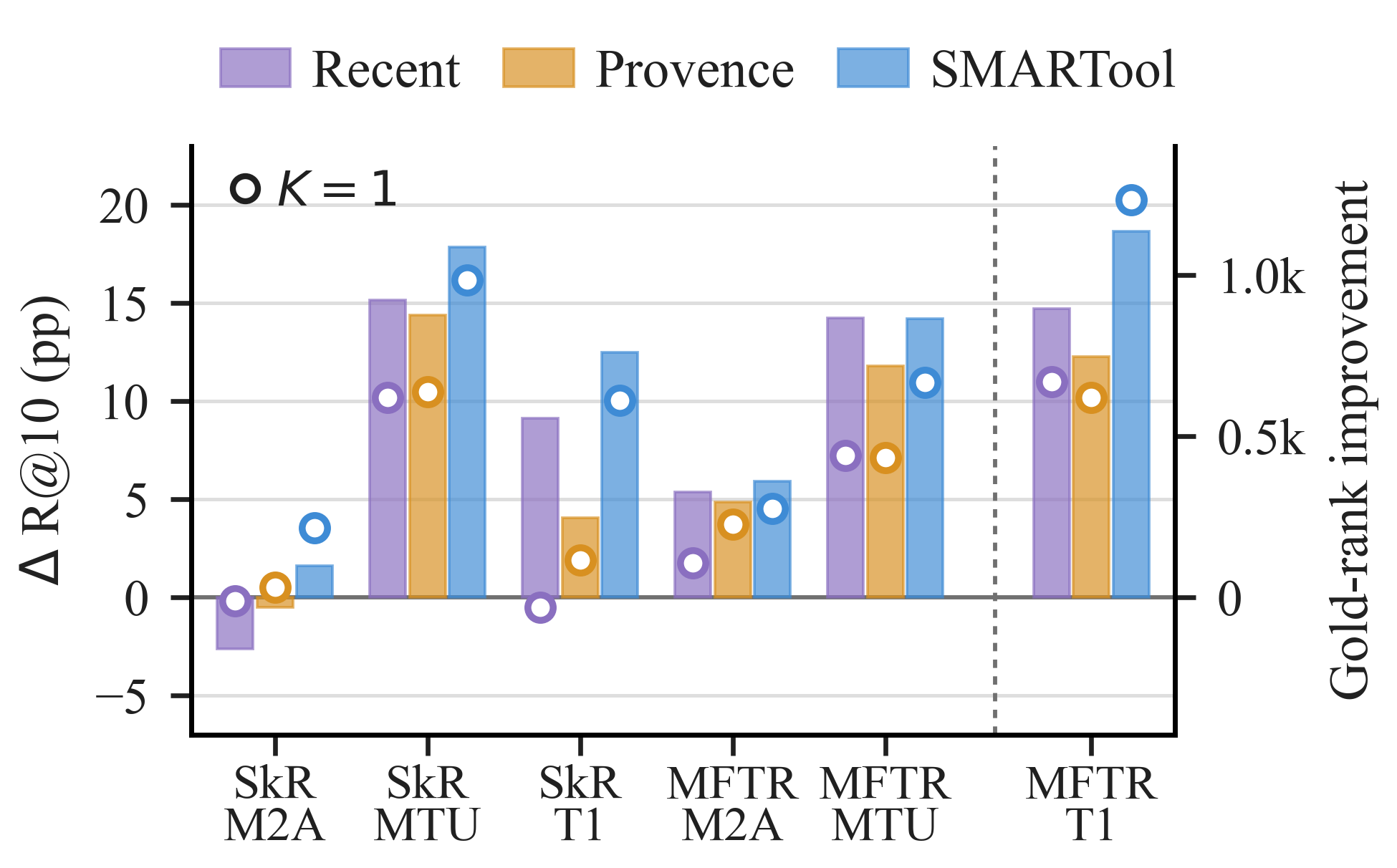}
    \caption{Transfer to downstream retrieval systems. Bars average changes
        over $K{=}1,2,3$, and circles show $K{=}1$. Left:
        $\Delta$Recall@10; right: MFTR$\cdot$T1 gold-rank improvement.
        Higher is better.}
    \label{fig:downstream-integration}
\end{figure}

Across the five Recall@10 groups in
Figure~\ref{fig:downstream-integration}, \textsc{SMARTool}'s budget average is
best or within 0.1 points of the best result. Its $K=1$ point is the strongest
among the compared selectors in every group, and on SkillRouter with
Mem2ActBench it is the only selector with a positive average change. The
utility ordering therefore remains informative after both learned reranking
and LLM-based query fusion rather than depending on a particular direct
retrieval function. This consistency is notable because the two downstream
systems change both how the query is represented and how candidate tools are
scored. The selector thus transfers a preference over historical evidence
rather than fitting the score geometry of its teacher retriever.

The benefit remains most visible under the smallest history budget. On the
challenging MFTR--T1 setting, one utility-selected record advances the mean
gold-tool rank from 2{,}349.4 to 1{,}115.7. The strongest relevance-based
alternative reaches 1{,}210.8 and requires two records. This result complements
the Recall@10 comparisons by showing that utility selection moves the target
tool substantially closer to the retrieval boundary even in the most difficult
pipeline setting.

\begin{rqfinding}{RQ3}
Without retraining, the learned utility ordering transfers from the in-domain
collection to MTU and T1, from the NV-Embed-v2 teacher to BGE and E5, and into
both learned-reranking and LLM-fusion pipelines. Its gains are most consistent
at $K=1$.
\end{rqfinding}

\section{Conclusion}

\textsc{SMARTool} structures interaction histories and learns signed
counterfactual retrieval utility in a confusable tool pool. Typed
records isolate evidence, the stress corpus exposes hidden
ambiguity, and CUL learns which records improve gold-tool ranking.
\textsc{SMARTool} improves query-only retrieval, separates from relevance under
transfer, and remains effective downstream without retraining. Pointwise
supervision establishes signed utility, while pairwise refinement improves
transferable ordering most at $K=1$. Retrieval effect should govern context
selection: on T1, one utility-selected record outperforms every wider baseline
window.

\bibliography{aaai2027}

\end{document}